\documentclass[]{aa}  

\usepackage{natbib}
\bibpunct{(}{)}{;}{a}{}{,}
\usepackage{graphicx}
\usepackage{revsymb}	
\usepackage{amsmath}	
\usepackage[usenames]{color}	
\usepackage{epstopdf}	
\usepackage{txfonts}
\usepackage{amssymb}
\usepackage{color}
\usepackage[justification=centering]{caption}
\usepackage{geometry} 
\usepackage{amssymb}
\usepackage{slantsc}
\usepackage{array}
\usepackage{url}
\usepackage{amsfonts}
\usepackage[colorlinks=true,linkcolor=blue, urlcolor=blue, citecolor=blue]{hyperref}
\usepackage{sidecap}
\usepackage{graphicx}
\usepackage{xcolor}
\usepackage{nicefrac}
\usepackage{subfigure}
\usepackage{epsfig}
\colorlet{rouge}{red!70!darkgray}

\begin{document}
\title{Markov Chain Monte Carlo analysis of seismic models of the solar core}
\author{T. Sandron\inst{1} \and G. Buldgen\inst{1} \and M. Kunitomo\inst{2} \and A. Noels\inst{1} \and M.A. Dupret\inst{1} \and R. Scuflaire\inst{1}}
\institute{STAR Institute, Université de Liège, Liège, Belgium \and Department of Physics, Kurume University, 67 Asahimachi, Kurume, Fukuoka 830-0011, Japan \\email: \texttt{t.sandron@outlook.com}}
\date{September, 2026}
\abstract{The proximity to the Sun and cutting-edge neutrino detectors allow for unprecedented study of the Sun’s interior, especially its temperature and chemical conditions in the core, a region inaccessible to global helioseismology. The recent detection of the CNO neutrino flux by Borexino has rekindled interest in determining the solar core’s composition, which is decisive for solving the solar modeling problem and may point to the need to revise standard solar models.}
{We aim to infer the detailed chemical properties of the solar core by combining the solar neutrino fluxes, the solar bolometric luminosity, and helioseismic profiles within an innovative framework. We also seek to evaluate the confidence level of the inferred central solar metallicity by investigating the impact of nuclear reaction rates and electronic screening on the inferred values.}
{We developed a static toy model of the solar core using a Markov Chain Monte Carlo (hereafter MCMC) algorithm, coupled with parametric profiles of composition and using helioseismic density and pressure profiles. Using this inference tool, we extend the concept of linear solar models, enabling us to correct model internal structure in order to reproduce the observed solar neutrino fluxes and luminosity.}
{We find that matching neutrino fluxes and the solar luminosity requires increasing the central metallicity and reducing the central hydrogen abundance. These results reveal that current uncertainties in reaction rates, combined with the large uncertainties on the measured CNO neutrino flux, prevent us from confidently determining the central metallicity. Overall, our findings suggest the need to revise standard solar models and emphasize the importance of considering planetary formation, as discussed in previous studies, along with mass-loss effects.}{}
\titlerunning{}
\maketitle
\section{Introduction}

Solar neutrinos have long held a special role in solar modeling. Their first detection in 1967 \citep[for a review of the Homestake experiment:][]{1994Davis_neutrinos} not only revealed the so-called ``solar neutrino problem'' \citep[][]{1994Davis_neutrinos,Bahcall1989,2004Bellerive,JCD2021} but also confirmed the robustness of solar models \citep[][]{1990Elsworth,JCD1996,2001TurckChieze,2003Couvidat,JCD2021}. Initially thought to be a flaw in solar models, this issue was resolved with the discovery of neutrino oscillations \citep[][]{1998Fukuda,2002Ahmad}, which strengthened confidence in standard solar models \citep[for a comprehensive review of the solar neutrino problem:][]{JCD2021}. This crisis ushered an era of remarkable scientific developments in solar astrophysics, theoretical and experimental physics. Beyond resolving this problem, solar neutrinos emerged as a unique diagnostic tool: they provide direct insight into the chemical and thermal conditions of the solar core, information that helioseismology alone cannot deliver \citep{Bahcall1989,Haxton2013,JCD2021}. In the Sun's core, neutrino production depends on nuclear reaction rates, chemical composition, temperature, the equation of state and radiative opacities \citep[][]{Bahcall1989,Mussack2011A,Vinyoles2017,JCD2021,Salmon2021,Villante2021,Deal2025,Sandron2026}. Thanks to the Sun's proximity and the sensitivity of modern detectors, neutrino observations can be compared to model predictions with remarkable precision, offering a stringent test of these microphysical ingredients. Such tests are vital for the upcoming PLATO mission, since these same ingredients set the accuracy with which stellar masses, radii, and ages can be inferred \citep{2014Lebreton,2019Buldgen_Kepler,Rauer2025,Khan_2026}.

Despite the many successes of helioseismology and solar physics \citep{KosovBCZ,JCD91Conv,Vorontsov1991,RichardY,DiMauro2002,BasuY2004}, they now face a stalemate given the existing controversy linked with the solar chemical composition \citep[see e.g.][]{Asplund2021,Magg2022}. The revision of the photospheric abundances by \cite{Asplund2021} marks a significant reversal in solar modeling, since models calibrated with these abundances now conflict with helioseismic constraints \citep[][]{TurckChieze2004,2008Guzik,Basu08,JCD2009,Buldgen2019R}. This revision is corroborated by independent helioseismic studies \citep{VorontsovSolarEnv2014,BuldgenZ,Buldgen2024Z} and a recent measurement of the solar abundance \citep[][]{2026Amarsi}. Additionally, the CNO neutrino fluxes detected by Borexino in 2020 \citep{Borexino2020} could not be accurately explained without considering the solar system's history \citep{Kunitomo2022}. The solar modeling problem is complex and not easily resolved, underscoring potential issues with current standard solar models, raising doubts about their reliability \citep[for a thorough discussion of the uncertainties affecting solar models: ][]{2025Buldgen}. 

In this study, we used the recent CNO flux Borexino detection to infer the solar core composition \citep[see][for a discussion]{2019Gough}. To achieve this goal, we developed a static toy model\footnote{In this study, ``toy model'' is used synonymously with `simplified/idealized' model.} of the solar core using an MCMC algorithm coupled with parametric profiles of composition. This inference tool helps us infer the chemical composition of the solar core from observed neutrino fluxes, bolometric luminosity, and inferred helioseismic profiles (density, pressure), guiding efforts to revise solar models, such as those of \citet{Kunitomo2021,Kunitomo2022,Kunitomo2025}. Typically, these inference tools build on the concept of linear solar models introduced by \cite{Villante2010}, correcting the structure of solar evolutionary model based on residuals between observed and predicted neutrino fluxes and luminosity. We also systematically test the effects of electronic screening of nuclear reactions and uncertainties in key nuclear reaction rates to fully assess the degree of confidence with which we can infer the solar core metallicity.

We start in Sect.~\ref{sec:MCMCapproach} by describing the MCMC approach and the development of the static toy model, and by presenting the model computation scheme. In Sect.~\ref{sec:CoreModels}, we present the set of solar core models we will use in our study. In Sect.~\ref{sec:ChemicalComposition}, we infer the solar core metallicity from these observational constraints and analyze the effects of electronic screening and reaction rate uncertainties. In Sect.~\ref{sec:ThermodynamicCoordinates}, we explore the dependence of MCMC solutions on thermodynamic variables. Then, in Sect.~\ref{sec:Disc}, we discuss the inferred results for the central metallicity and how they compare with existing work that relies on the solar system’s history.

\section{MCMC approach}\label{sec:MCMCapproach}
The sensitivity of neutrino fluxes to conditions in the solar core, combined with high-quality data on fluxes and luminosity, allows us to infer the internal structure of the Sun's core as seen by neutrinos. To explore this, we developed a static toy model of the solar core using an MCMC algorithm coupled with parametric profiles for composition. In this approach, we correct the internal structure of solar evolutionary models focused on the core at the solar age ($\tau_\odot =4.57\times10^9\,\text{yr}$ \citep{1995Bahcall}), based on residuals between predicted and observed neutrino fluxes. This section describes the development of our static toy model of the solar core, which is based on an MCMC analysis of the observational constraints listed in Table~\ref{table:Observational_constraints}. In Sect.~\ref{sec:ToyModel} we describe the development of this MCMC approach and present the parametric profiles of the solar core's chemical composition. Section~\ref{sec:CoreModelscomputation} outlines the main computational steps of the toy model.

\begin{table}
\caption{Observational constraints.}             
\label{table:Observational_constraints}     
\centering     
\resizebox{\linewidth}{!}{
\begin{tabular}{c c c c}         
\hline\hline                       
Parameter & Value & Uncertainty & Unit \\    
\hline                                  
    $L_\odot$ & $3.828$\tablefootmark{a} & $\pm\;0.0014$ & $10^{33}\,\text{erg}\,\text{s}^{-1}$ \\[2pt]     
    $\phi_\mathrm{pp}$ & $5.971$\tablefootmark{b} & $^{+0.037}_{-0.033}$ & $10^{10}\,\text{s}^{-1}\,\text{cm}^{-2}$ \\[2pt]
    $\phi_\mathrm{^7\mathrm{Be}}$ & $4.80$\tablefootmark{b} & $^{+0.24}_{-0.22}$ & $10^{9}\,\text{s}^{-1}\,\text{cm}^{-2}$ \\[2pt]
    $\phi_\mathrm{^8\rm{B}}$ & $5.16$\tablefootmark{b} & $^{+0.13}_{-0.09}$ & $10^{6}\,\text{s}^{-1}\,\text{cm}^{-2}$ \\[2pt]
    $\phi_\mathrm{CNO}$ & $6.7$\tablefootmark{c} & $^{+1.2}_{-0.8}$ & $10^{8}\,\text{s}^{-1}\,\text{cm}^{-2}$ \\
\hline\hline                                            
\end{tabular}
}
\tablefoot{
\tablefoottext{a}{Value and uncertainties from \citet{Mamajek2015}.}
\tablefoottext{b}{Value and uncertainties from \citet{OrebiGann2021}.}
\tablefoottext{c}{Value and uncertainties from \citet{Basilico2023}.}
}
\end{table}

\subsection{Parametrization of the solar core profiles}\label{sec:ToyModel}
The toy model of the solar core is constructed in the $[0,0.3]\,R_\odot$ region, where neutrinos are produced. Additionally, solar models typically display a luminosity plateau around $0.3\,R_\odot$, aligning with the solar value within uncertainties. This plateau indicates that above this point, all energy generated in the core is transported directly to the surface. Our solar core model must precisely reproduce the solar luminosity, $L_\odot$, at this limit, ensuring that the right amount of energy is produced in the solar core under the assumption of thermal equilibrium.

To reproduce the solar neutrino fluxes and the solar luminosity, we developed a parametrization of the composition profile in the solar core (below $0.3\,R_\odot$) for the hydrogen and metal abundances, $X$ and $Z$. At $0.3\,R_\odot$, the model's composition profiles match those of a calibrated non-standard solar model \citep{Sandron2026}. This indicates that beyond this limit, the composition profile is derived from the evolutionary model, unaffected by the core parametrization, and based on evolutionary calculation. This hypothesis has no impact on our conclusions, but allows us to fix the heavy element abundances and provide a necessary anchoring point to our method. Our parametric core model will be developed using helioseismic coordinates, with density and pressure profiles determined to $0.1\%$ precision from helioseismic data \citep{Buldgen2020}.

$X(r)$ is determined by hydrogen burning from ZAMS to the solar age: the region depleted in hydrogen expands outward with time. The $X(r)$ profile at the solar age is well fitted by the sum of two Gaussians. On the other hand, $Z(r)$ at the solar age is characterized by three regions: a high-Z central region produced by the incomplete CNO cycle in the early MS, a gradually varying outer region due to gravitational settling, and a transition region with a steep profile. This profile is reproduced by a sigmoid function. The solution is clearly not unique (e.g., \citet{Buldgen2025b}). For the $\rm{X}$ profile:
\begin{align}
    X(r) = X_{\rm{ref}} + \frac{X_{\rm{C}}-X_{\rm{ref}}}{H_{\rm{0}}-H_{\rm{ref}}}(H(r)-H_{\rm{ref}})\;,
    \label{eq:Xparametric}
\end{align}
with, $r$ denoting the normalized radial coordinate, $H(r) = \alpha_1\exp\left(-0.5\left(\frac{r-\mu}{\,\sigma}\right)^2\right) + (1-\alpha_1)\exp\left(-0.5\left(\frac{r-\mu}{\beta\,\sigma}\right)^2\right)$ , $H_0\equiv H(r=0)$, $H_{\rm{ref}}\equiv H(r=0.\,3R_\odot)$ and $X_{ref} = X(r=0.3\,R_\odot) = 1-Z_{\rm{ref}}-0.268$, with $Z_{\rm{ref}}=Z(r=0.3\,R_\odot)$, the metallicity value of a solar evolutionary model \citep{Sandron2026}, and $Y(r=0.3\,R_\odot) = 0.268$ is the helium mass fraction value obtained from extrapolating the envelope value \citep{BasuYSun,BuldgenZ}, with atomic and macroscopic diffusion taken into account. For the $Z$ profile: 
\begin{align}
    Z(r) = -A(F(r) - F_0) + Z_C - mr\;,
    \label{eq:Zparametric}
\end{align}
with $F(r) = \frac{1}{1+\exp(-k(r-x_t))^{\alpha_2}}$, $F_0 \equiv F(r=0)$ and $F_{\rm{ref}} \equiv F(r=0.3R_\odot)$. Finally, for the $\rm{Y}$ profile: 
\begin{align}
    Y(r) = 1 - X(r) - Z(r)\;.
\end{align}
Such parametric profiles allow us to interpret $X_{\rm{C}}$ and $Z_{\rm{C}}$ as the central hydrogen abundance and metallicity in the solar core, respectively. Indeed, for $r=0$, Eq.~\ref{eq:Xparametric} leads to $X(r=0)=X_{\rm{C}}$ and Eq.~\ref{eq:Zparametric} to $Z(r=0)=Z_{\rm{C}}$.

\begin{figure}[htbp]
    \centering
    \includegraphics[width=1\linewidth]{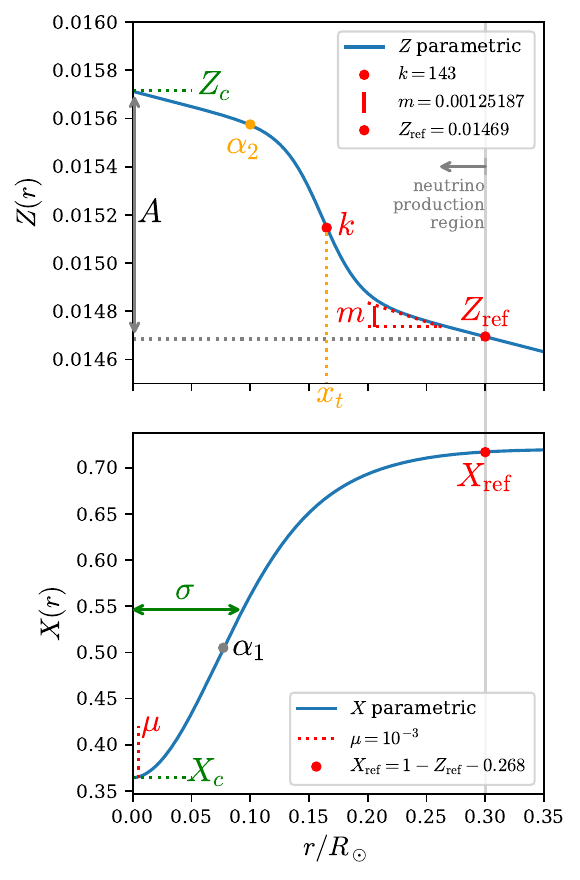}
    \caption{Upper panel: Abundance profile of heavy elements, $Z(r)$, from the parametric profiles applied to an evolutionary model, as a function of the normalized solar radius. Lower panel: Similar to upper panel but for the hydrogen mass fraction, $X(r)$. The green parameters are the free ones, while the values of the orange parameters are determined by performing a \texttt{curvefit} on the profile of an evolutionary solar model. The non-colored parameters are connected to the other parameters through the relations provided in the text.}
    \label{fig:ParametricProfiles}
\end{figure}

Figure~\ref{fig:ParametricProfiles} illustrates the parametrizations of the solar core composition profiles. The hydrogen core abundance depends on five parameters: the central hydrogen mass fraction $\rm{X}_C$, the Gaussian mean $\mu$, the width $\,\sigma$, the core weight $\alpha_1$, and a broadening factor $\beta$ for the tail. The last two are related through the relation: $\beta=1/\alpha_1$, which ensures $\beta$ always exceeds 1, since $\alpha_1 \in [0,1]$. The Z profile uses six parameters: the central metallicity $\rm{Z}_C$, the amplitude of the sigmoid function $A$, the growth rate factors $\alpha_2$ and $k$ (acting at the anchor points shown in Fig.~\ref{fig:ParametricProfiles}), the transition position $x_t$, and a linear tilt $m$. Free parameters are shown in green, while fixed parameters, with values derived from comparisons with solar evolutionary models, are displayed in red. The orange parameters are determined by performing a \texttt{curvefit} on the profile of an evolutionary solar model and the non-colored parameters are connected to the other parameters through the relations provided in the text.
To reduce the problem's dimensionality, we related the contrast between core and surface metallicity to other parameters using the continuity condition at $r=0.3\,R_\odot$. Solving for $A$, one finds
\begin{align}
     A = -(Z_{\rm{ref}} - Z_{\rm{C}} + 0.3m)/(F_{\rm{ref}}-F_0)\;.
\end{align}

\subsection{Solar core models computations}\label{sec:CoreModelscomputation}
The structures of the solar core models presented in this work were computed using routines from the Liège Stellar Evolution Code~\citep[CLES][]{ScuflaireCles}, combined with an MCMC algorithm to optimize the free parameters of the parametric profiles to fit the solar neutrino fluxes and the solar luminosity. The general steps of the MCMC algorithm are presented as follows:
\begin{itemize}
    \item Starting with a parameter vector $\boldsymbol{\mathcal{P}} = (X_{\rm{C}},\,\sigma,\beta,Z_{\rm{C}})$, we then calculate the parametric profiles, $X(r)$ and $Z(r)$.
    \item Then, within CLES routines, we derive the corresponding temperature profile solving the equation of state:
    \begin{align}
        T=T(P,\rho,X,Z)\;.
        \label{eq:EOS}
    \end{align}
    The density, $\rho$, and pressure, $P$, profiles are constrained by helioseismology, and the $\rm{X}$ and $\rm{Z}$ profiles are parametric. Therefore, the temperature, $T(r)$, satisfies the set of thermodynamic quantities ($P_{\rm{helio}}$, $\rho_{\rm{helio}}$, $X$, $Z$).
    \item Given this temperature profile, the energy generation rate from nuclear reactions, $\epsilon$, is obtained by using tables for nuclear reaction rates (Sect.~\ref{sec:CoreModels}).
    \item Once this quantity is obtained, the neutrino fluxes are computed as follows:
    \begin{align}
        \phi_\nu = \frac{1}{4\pi d^2}\int \varphi_\nu(r)\, dr\;,
    \end{align}
    with $d=1\,\rm{au}$ and with $\varphi(r)$, the neutrino production per unit length in the solar interior, $\varphi_\nu(r)= \frac{4\pi r^2}{1+\delta_{jk}}\mathcal{N}_j\mathcal{N}_k N_A^2 \rho^2\langle\,\sigma v\rangle_{jk}$, for which the various expressions are expressed in Eqs.~\ref{eq:phipp}-\ref{eq:phiCNO}. $\mathcal{N_{X}}$ is the abundance in $ \left[\rm{mol/g}\right]$, $N_{A}$ is Avogadro's number, $\langle\,\sigma v\rangle_{XX}$ are the various average cross sections for the different reactions considered here, and $\rho$ is the local density.
    \item The solar luminosity can be derived from the energy conservation equation:
    \begin{equation}
        \frac{d L}{dr} = 4\pi r^2 \rho_{\rm{helio}}\;\epsilon\;,
    \end{equation}
    with $L$ representing the luminosity.
    \item The algorithm then compares the computed value vector $\boldsymbol{\mathcal{C}} =(\phi_{\text{pp}}',\phi_{^7\text{Be}}',\phi_{^8\text{B}}',\phi_{\text{CNO}}',L')$ with the observations vector $\boldsymbol{\mathcal{O}} = (\phi_{\text{pp}},\phi_{^7\text{Be}},\phi_{^8\text{B}},\phi_{\text{CNO}},L_\odot)$ (cf. Table \ref{table:Observational_constraints}), using the logarithm of the likelihood:
\begin{align}
    \ln (\mathcal{L}) = -\frac{1}{2}\chi^2,
\end{align}
with $\chi^2 = \sum\limits_{i} \left(\frac{\boldsymbol{\mathcal{C}}_{i}-\boldsymbol{\mathcal{O}}_{i}}{\,\sigma_{\boldsymbol{\mathcal{O}}_{i}}}\right)^2$.
    \item It then updates the parameter vector $\boldsymbol{\mathcal{P}} = (X_{\rm{C}},\,\sigma,\beta,Z_{\rm{C}})$ accordingly, and the loop starts again.
    \item Once convergence is achieved, the parameter vector $\boldsymbol{\mathcal{P}}_{med}$, corresponding to the median values of the parameter posterior distributions, is selected, and $\boldsymbol{\mathcal{C}}_{med}(\phi_{\text{pp},med},\phi_{^7\text{Be},med},\phi_{^8\text{B},med},\phi_{\text{CNO},med},L_{med})$ is calculated, representing the model's solution. The parameter errors correspond to the $16^\text{th}$ and $84^\text{th}$ percentiles of the parameter posterior distributions, assuming a Gaussian distribution.
\end{itemize}

Typically, this MCMC converges within a few hours. We use the python package \texttt{ptemcee}~\citep{2013Foreman_MCMC,2016Vousden_ptemcee} with a \texttt{pool} of walkers to improve computational speed.

\section{Solar core models}\label{sec:CoreModels}
Table~\ref{tab:MCMC_results} presents all the static solar core models computed in this study, based on MCMC inference tool described in Sections~\ref{sec:ToyModel} and \ref{sec:CoreModelscomputation}. Some models use pressure and density profiles derived from helioseismic data \citep{Buldgen2020}, while those labeled MB22 use profiles from a solar evolutionary model calibrated to reproduce the solar metallicity $(Z/X)_{\rm{S}}$ of \citet{Magg2022}. This allows us to test the importance of the density and pressure coordinates in the inference procedure. Regardless of the thermodynamic profiles, the solar evolutionary model (hereafter NSSM AAG21), corrected using this MCMC tool, reproduces the solar metallicity of $(Z/X)_{\rm{S}}$ of \citet{Asplund2021} and includes a parametric turbulent diffusion coefficient at the BCZ following \citet{Proffitt1991}, to reproduce solar lithium and beryllium depletions \citep{Wang2021,Amarsi2024}. All solar core models use FreeEOS \citep{Irwin}, which is based on minimizing the free energy in the chemical picture. More specifically, we use the EOS1 version, in which all 295 ionization states of the 20 elements are treated in detail. This is the recommended EOS, as it agrees quite well with OPAL EOS results for the solar case \citep{Irwin}. Concerning opacities, we use the OPAL tables \citep{OPAL}. For nuclear reaction rates, we considered SFIII \citep{Acharya2025}, SFII \citep{Adelberger}, NACRE II \citep{Xu2013}, and the latter combined with recent theoretical corrections of \citet{2026Barlucchi} to the $\rm{p}(\rm{p},\overline{\nu}_ee^-)\rm{d}$ reaction (hereafter NACRE II-pp2026). Some models were computed without electronic screening by setting the screening coefficient to 1 to simulate dynamical screening. Since there is no consensus on dynamical screening, some models omit electronic screening only for the ppI chain, as explored in \citet{Mussack2011A}, while others omit it for the ppI, ppII, and ppIII chains alike. We also examine the effects of modified reaction rates based on reported uncertainties. Some reference publications \citep{Villante2021} report uncertainties in key reactions, and in this work, we will investigate the impact of these uncertainties on the toy model's results. We focus here on two reactions:
\begin{align}
^{7}\rm{Be} + \rm{p} &\rightarrow \rm{^{8}B}+ \gamma \label{eq:Boron}\\
^{14}\rm{N} + \rm{p} &\rightarrow \rm{^{15}O} + \gamma. \label{eq:CNO}
\end{align}
The first reaction is immediately followed by disintegration of $^{8}\rm{B}$ into $^{8}\rm{Be}^{*}$, which is responsible for $\phi_{\rm{B}}$, while the second is the so-called ``bottleneck reaction'' of the CNO cycle, directly impacting $\phi_{\rm{CNO}}$. Each reaction has its own uncertainties, with \citet{Acharya2025} reporting $3.41\%$ for reaction~\ref{eq:Boron} and $8.4\%$ for reaction~\ref{eq:CNO}. Higher uncertainties, around $10\%$ and $25\%$, are reported in \citet{Villante2021} following the recommendations of \citet{Adelberger2011} and \citet{Marta2011}. We thus explore the possibility that these reactions have higher rates. Research on both reaction rates continues actively. Independent measurements and calculations of these rates conflict with SFIII's recommended value \citep[e.g.,][]{Chen2025,Tursunov_2026_7Bep}, indicating that the theoretical and experimental understanding of these reactions requires further investigations.

\begin{table*}[tbp]
\caption{Results from the MCMC analysis.}
\label{tab:MCMC_results}
  \centering
  \resizebox{\linewidth}{!}{
\begin{tabular}{r | c| c| c}
\hline \hline
\textbf{Name}&\textbf{$\rm{X}_{\rm{C}}$}&\textbf{$\rm{Z}_{\rm{C}}$}&\textbf{$\rm{L}_{\rm{surf}}$}[$10^{33}\,\rm{erg\,s^{-1}}$]\\ \hline
NSSM AAG21\tablefootmark{a} & $0.3653$ & $0.01567$  & 3.8227 \\
K2-MZvar-TM\tablefootmark{b} & $0.3578$ & $0.01618$  & 3.8421 \\
MCMC (SFIII) &  $0.3474^{+0.003729}_{-0.006483}$ & $0.01928^{+0.002511}_{-0.002238}$  & 3.8263 \\
MCMC (SFII) & $0.3443^{+0.004300}_{-0.006692}$ & $0.02142^{+0.003098}_{-0.002380}$  & 3.8204 \\
MCMC (NACRE II - pp2026) & $0.3473^{+0.003795}_{-0.006307}$ & $0.01908^{+0.002433}_{-0.002124}$  & 3.8291 \\
MCMC (SFIII Screening Off - ppI) &  $0.3416^{+0.005441}_{-0.006635}$ & $0.02352^{+0.003172}_{-0.003280}$  & 3.8283 \\
MCMC (SFIII Screening Off - ppI-II-III ) & $0.3245^{+0.008522}_{-0.005449}$ & $0.02080^{+0.002905}_{-0.003086}$ & 3.8353 \\
MCMC (NACRE II - pp2026) Be$^{7}$(3.41\%) &  $0.3489^{+0.003905}_{-0.005795}$ & $0.01898^{+0.002536}_{-0.002164}$  & 3.8166 \\
MCMC (NACRE II - pp2026) N$^{14}$(30\%) & $0.3478^{+0.003906}_{-0.007015}$ & $0.01785^{+0.002657}_{-0.001995}$  & 3.8226 \\
MCMC (NACRE II - pp2026) Be$^{7}$(3.41\%) N$^{14}$(30\%)& $0.3498^{+0.004063}_{-0.006464}$ & $0.01770^{+0.002562}_{-0.002032}$  & 3.8241 \\
MCMC (NACRE II - pp2026) Be$^{7}$(0.98\%) N$^{14}$(30\%)& $0.3460^{+0.004650}_{-0.006444}$ & $0.01767^{+0.002616}_{-0.002045}$  & 3.8201  \\
MCMC (NACRE II - pp2026) Be$^{7}$(10.0\%) N$^{14}$(30\%)& $0.3538^{+0.003499}_{-0.005509}$ & $0.01759^{+0.002297}_{-0.002154}$ & 3.8249 \\
MCMC MB22 (NACRE II - pp2026)& $0.3461^{+0.003874}_{-0.006424}$ & $0.01875^{+0.002650}_{-0.002124}$  & 3.8230 \\
MCMC MB22 (SFIII Screening Off - ppI )&  $0.3408^{+0.005538}_{-0.005783}$ & $0.02326^{+0.003207}_{-0.003192}$ & 3.8148 \\
MCMC MB22 (SFIII Screening Off - ppI-II-III )& $0.3241^{+0.007199}_{-0.005980}$ & $0.02027^{+0.002762}_{-0.002948}$ & 3.8305 \\
MCMC MB22 (NACRE II - pp2026) Be$^{7}$(10.0\%) N$^{14}$(30\%)& $0.3532^{+0.003452}_{-0.005585}$ & $0.01748^{+0.002432}_{-0.002169}$ & 3.8206 \\
\hline
\end{tabular}
}
\tablefoot{The median values and their $1\,\sigma$ uncertainties for the central hydrogen abundance: $\rm{X}_C$ and the central metallicity: $\rm{Z}_C$. The surface luminosity, $L_{\rm{surf}}$, is computed using the median values of the free parameters. \tablefoottext{a}{This model is taken from \citet{Sandron2026}}.\tablefoottext{b}{This model is taken from \citet{Kunitomo2025}}}
\end{table*}

\section{Results}
This section presents results from the MCMC inference tool that aim to correct the internal structure of solar evolutionary models, restricted to the core, to match solar neutrino fluxes and luminosity using helioseismic density and pressure profiles. In Sect.~\ref{sec:ChemicalComposition}, we present the outcomes of this MCMC inference tool and in Sect.~\ref{sec:ThermodynamicCoordinates}, we examine the dependence of the solution on thermodynamic coordinates.

\subsection{Chemical composition effects}\label{sec:ChemicalComposition}

\begin{figure*}[tbp]
    \centering
    \includegraphics[width=1\linewidth]{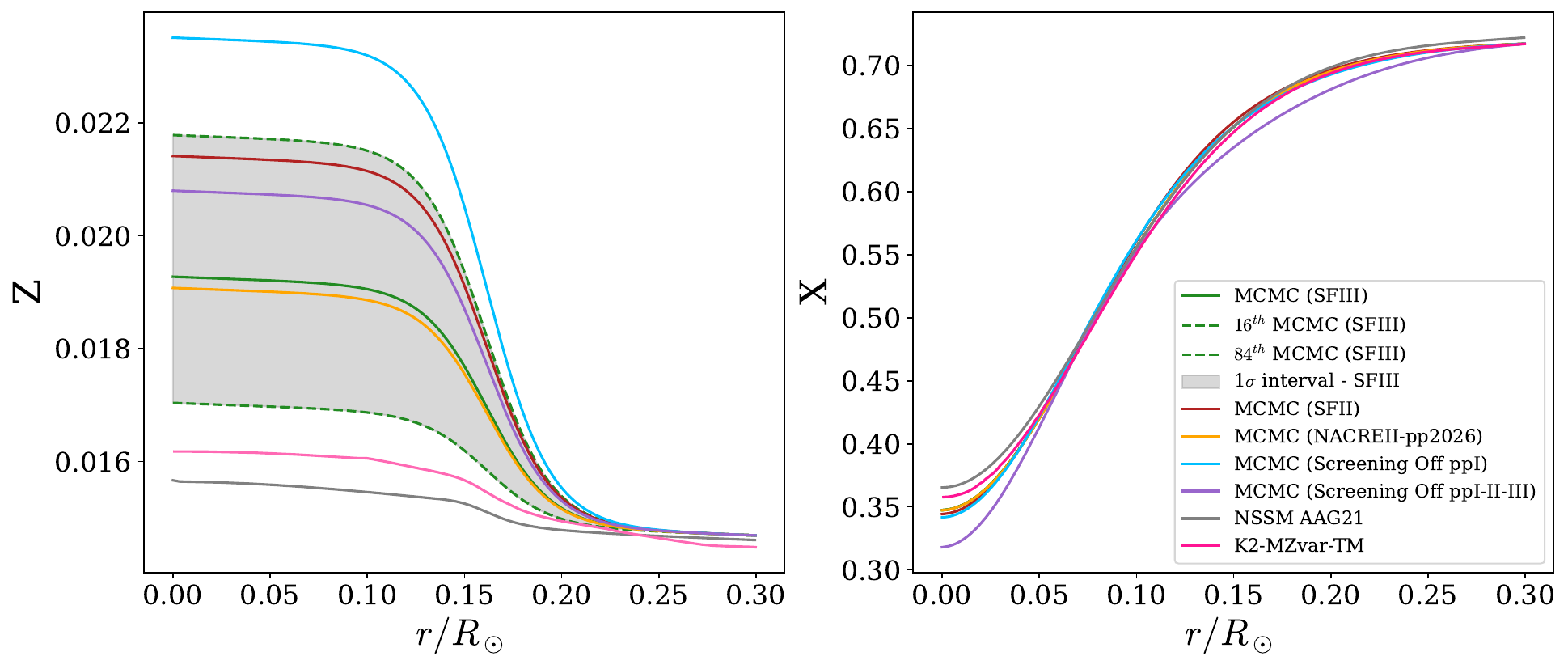}
    \caption{Inferred hydrogen and metallicity profiles of the solar core for various models, based on the median values of the free parameters, listed in Table~\ref{tab:MCMC_results}, which employ different nuclear reaction rates and electronic screening configuration and reproduce the $(\rm{Z}/\rm{X})_S$ of AAG21. For comparison, the evolutionary solar model from \citet{Kunitomo2025} (K2-MZvar-TM) and the NSSM AAG21 evolutionary model \citep{Sandron2026} are also shown. Left panel: Inferred metallicity profile of the solar core. Right panel: Inferred hydrogen mass fraction profile of the solar core. The 1$\,\sigma$ uncertainty interval around the $\rm{Z}_C$ median value of the MCMC (SFIII) core model is also displayed.}
    \label{fig:Composition_profiles_compi+screening}
\end{figure*}

\begin{figure*}[tbp]
    \centering
    \includegraphics[width=1\linewidth]{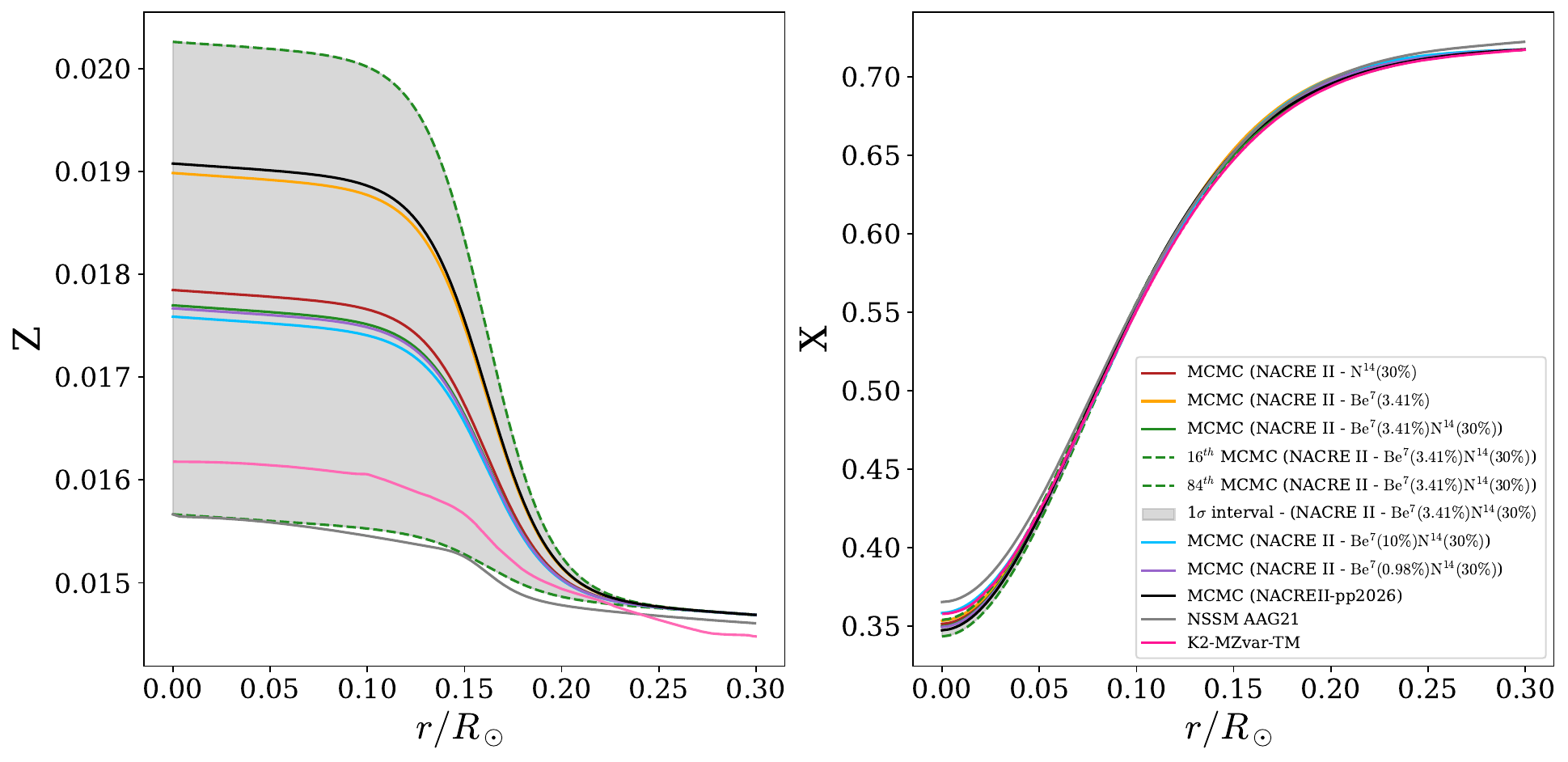}
    \caption{Inferred hydrogen and metallicity profiles of the solar core for various models, based on the median values of the free parameters, listed in Table~\ref{tab:MCMC_results}, which consider different nuclear reaction rates uncertainties and reproduce the $(Z/X)_S$ of AAG21. For comparison, the evolutionary solar model from \citet{Kunitomo2025} (K2-MZvar-TM) and the NSSM AAG21 evolutionary model \citep{Sandron2026} are also shown. Left panel: Inferred metallicity profile of the solar core. Right panel: Inferred hydrogen mass fraction profile of the solar core. The 1$\,\sigma$ uncertainty interval around the $\rm{Z}_C$ median value of the MCMC (NACRE II-pp2026)$\text{Be}^7(3.41\%)\text{N}^{14}(30\%)$ core model is also displayed.}
    \label{fig:Composition_profiles_nuc_unc}
\end{figure*}

\begin{figure*}[tbp]
    \centering
    \includegraphics[width=1\linewidth]{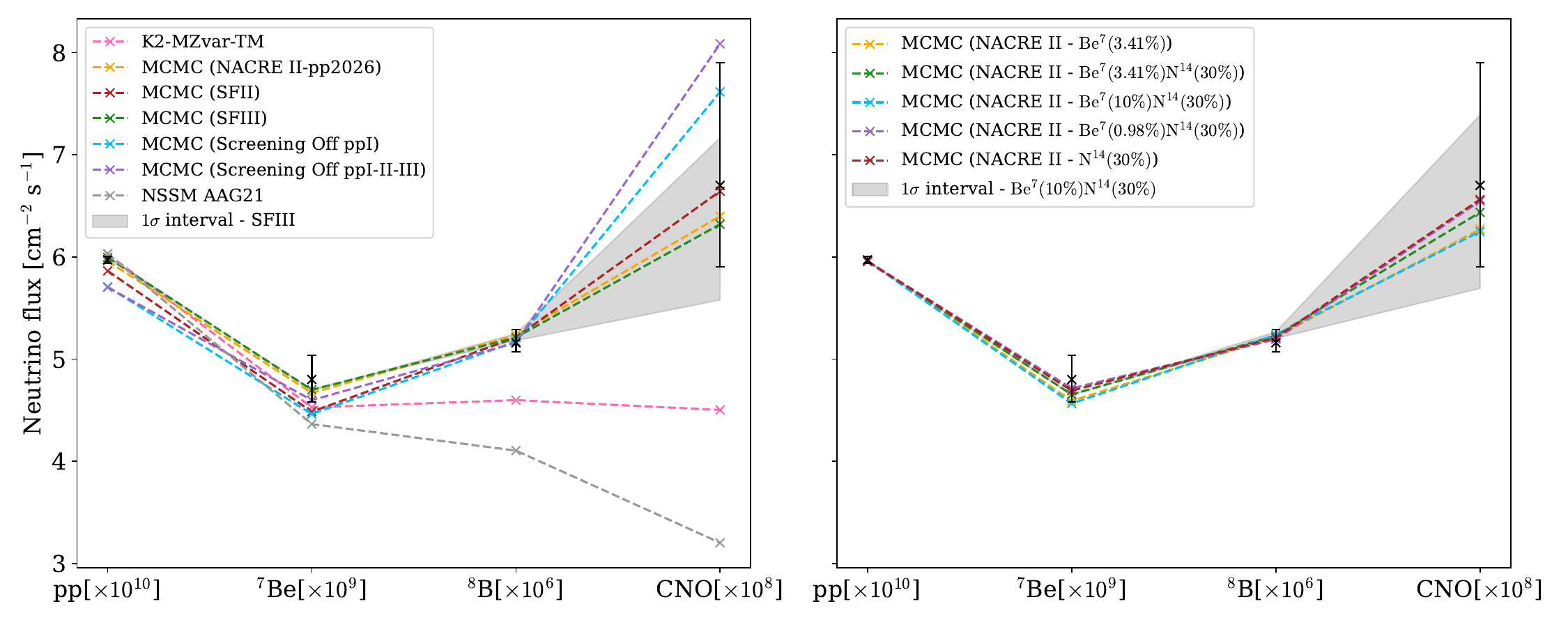}
    \caption{\textit{Left:} Predicted solar neutrino fluxes ($\text{pp},{^7}\text{Be},{^8}\text{B}$ and $\text{CNO}$) for different solutions of the MCMC core model are shown using the median values of the final parameters distributions. These models employ various nuclear reaction rate compilations: SFIII, NACRE II-pp2026, and SFII and some employ various configurations for the electronic screening of nuclear reactions. For comparison, neutrino fluxes from an evolutionary solar model and from \citet{Kunitomo2025} (K2-MZvar-TM) are also displayed. \textit{Right:} Same fluxes for models considering modifications to both $^7\text{Be}(\text{p},\gamma){^8\text{B}}$ and $^{14}\text{N}(\text{p},\gamma){^{15}\text{O}}$ reaction rates. We additionally overlaid the fluxes calculated within the $1\,\sigma$ uncertainty interval around the Z median value. }
    \label{Fig:neutrinoflux_ZMCMC}
\end{figure*}

 In this subsection, we present results from analyzing solar neutrino fluxes using an MCMC algorithm that incorporates parametric composition profiles of the solar core, while using helioseismic pressure and density profiles. A temperature profile is derived alongside the updated composition profiles via the equation of state, Eq.~\ref{eq:EOS}. Figures~\ref{fig:Composition_profiles_compi+screening}-\ref{fig:Composition_profiles_nuc_unc} illustrate the composition profiles inferred by the MCMC for different solar core models constructed with this approach. It provides a summary of results for various nuclear reaction rate compilations (SFIII, SFII, NACRE II-pp2026), different electronic screening configurations, and the impact of reaction rate uncertainties. The comparison between the model-predicted neutrino fluxes and observed data is shown in Fig.~\ref{Fig:neutrinoflux_ZMCMC}. Additionally, some posterior distributions for the composition profile parameters, as defined in the Eqs.~\ref{eq:Xparametric}-\ref{eq:Zparametric}, are included in the appendix (cf. Figs.~\ref{app:corner_MCMC_SFIII}-\ref{app:corner_MCMC_Screening}). Table~\ref{tab:MCMC_results} reports the median values of $Z_{\rm{C}}$ and $X_{\rm{C}}$ with their $1\,\sigma$ uncertainties.

As observed in Table~\ref{tab:MCMC_results} and Figs.~\ref{fig:Composition_profiles_compi+screening}-\ref{fig:Composition_profiles_nuc_unc}, all core models computed using this MCMC approach tend toward higher central metallicity and lower central hydrogen abundance, compared to an evolutionary solar model. It can also be noticed, from Table~\ref{tab:MCMC_results} and Fig.~\ref{fig:Composition_profiles_compi+screening}, that changing the nuclear reaction rate compilations considerably affects the inferred composition of the solar core. Specifically, compared to a non-standard solar evolutionary model, the central median value of the metallicity needs to be increased by up to $Z_C=0.02142$ ($+37\%$) with SFII, and at least $Z_C=0.01908$ $(+22\%)$ with NACRE II-pp2026. Removing the electronic screening leads to even higher central metallicity, as seen from Table~\ref{tab:MCMC_results} and Fig.~\ref{fig:Composition_profiles_compi+screening}, reaching $Z_C=0.02080$ ($+33\%$) when ppI, ppII, and ppIII are unscreened, and up to $Z_C=0.02352$ ($+50\%$) with only ppI unscreened. Including reaction rate uncertainties lowers the estimated central metallicity, as illustrated in Table~\ref{tab:MCMC_results} and Fig.~\ref{fig:Composition_profiles_nuc_unc}, which can be as high as $Z_C=0.01898$ ($+21\%$) with a $3.41\%$ increase in the $^7\text{Be}(\text{p},\gamma)^{8}\text{B}$ reaction rate, or as low as $Z_C=0.01759$ ($+12\%$) in the ``extreme'' case of combined uncertainties, involving a $10\%$ and a $30\%$ increase in the $^7\text{Be}(\text{p},\gamma)^{8}\text{B}$ and $^{14}\text{N}(\text{p},\gamma)^{15}\text{O}$ reaction rates, respectively. Concerning central hydrogen abundance, it has decreased in all core models, with the lowest value $X_C=0.3245$ ($-11\%$) for the unscreened pp chain, and the highest $X_C=0.3538$ ($-3\%$) for the core model with combined reaction rates uncertainties in the ``extreme'' case.

Figure~\ref{Fig:neutrinoflux_ZMCMC} shows that most solar core models are consistent with the observed solar neutrino fluxes. However, some models, especially those without screening, combined uncertainties, or SFII, exhibit some discrepancies. Notably, core models without screening and MCMC (SFII) differ from the observed $\phi(\text{pp})$ by $7\,\sigma$ and $2.3\,\sigma$, respectively. For the $\phi(^7\text{Be})$ constraint, MCMC (NACRE II-pp2026) $\text{Be}^7(10\%) \text{N}^{14}(30\%)$ differs by just $0.02\,\sigma$, while MCMC (SFIII Screening Off - ppI) and MCMC (SFII) are around $0.5\,\sigma$ and $0.4\,\sigma$, respectively. Only the core model with electronic screening deactivated for the ppI, ppII, and ppIII chains shows a minor disagreement of $0.2\,\sigma$ with Borexino's CNO flux measurement. Concerning the solar luminosity computed for these models, as indicated in Table~\ref{tab:MCMC_results}, only MCMC (NACRE II-pp2026) and MCMC (SFIII Screening Off - ppI) reproduce it within uncertainties. However, it is important to emphasize that these values are computed using the marginal median values of the parameter posterior distributions which do not necessarily produce the best fit to all constraints. Slightly adjusting the $Z_{\rm{C}}$ parameter within the uncertainties around its median value can help in recovering the solar luminosity and does not significantly impact the solar neutrino fluxes.

\subsection{Thermodynamic coordinates}\label{sec:ThermodynamicCoordinates}

\begin{figure*}[tbp]
    \centering
    \includegraphics[width=1\linewidth]{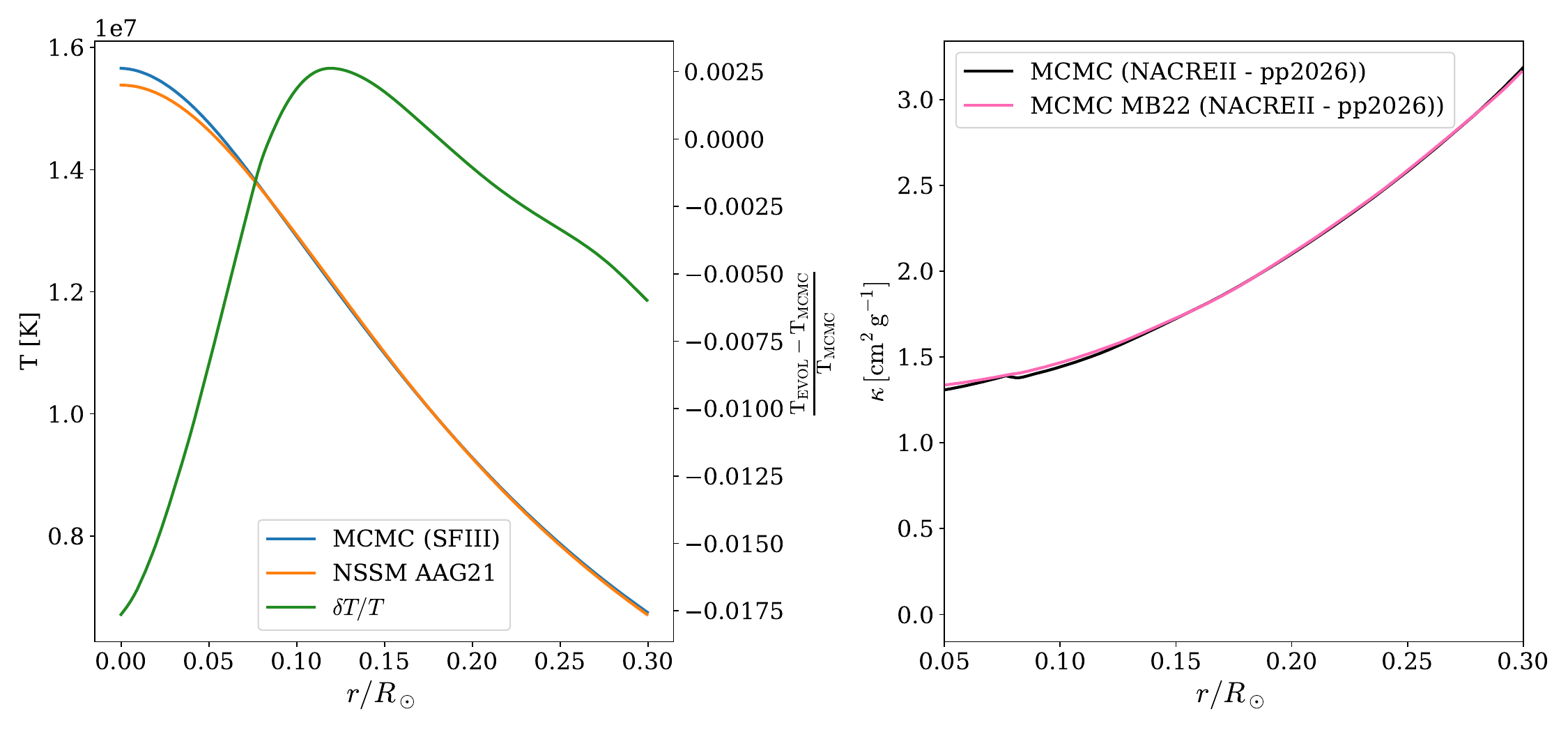}
    \caption{\textit{Left}: Left axis: Temperature profile of the solar core model MCMC (SFIII), obtained by solving the equation of state Eq.~\ref{eq:EOS}, compared to the one of an evolutionary solar model (NSSM AAG21 \citep{Sandron2026}). Right axis: Relative difference between the temperature profile of NSSM AAG21 and MCMC (SFIII). \textit{Right}: Profile of the radiative opacity, $\kappa$, for various MCMC core models listed in Table~\ref{tab:MCMC_results}.}
    \label{fig:twinplot_temp_kappa}
\end{figure*}

Figure~\ref{fig:twinplot_temp_kappa} shows the opacity profiles derived from solving the radiative transfer equation:
\begin{align}
    L = -\frac{16\pi r^2acT^3}{3\kappa\rho}\frac{dT}{dr}\;,
    \label{eq:radiativetransferEn}
\end{align}
with $\kappa$ the radiative opacity, $c$ the speed of light, $a$ the radiative constant (= $7.57\times10^{-15}\,\text{erg.cm}^{-3}\text{.K}^{-4}$ \citep{kippenhahn}), and $dT/dr$ the temperature gradient.

We observe that around $0.08\,R_\odot$, there is a clear discontinuity in the opacity profile, caused by a helioseismic inversion artifact \citep{Buldgen2020}, which warrants further investigation during early solar core model development. The profile is not shown below $0.05\,R_\odot$, where it becomes poorly constrained. Consequently, this section explores the effect of using thermodynamic quantities, $P\;\&\;\rho$, from a high-metallicity evolutionary solar model, NSSM MB22 \citep{Sandron2026}, while still matching the AAG21 photospheric abundances. This means our core models use thermodynamic coordinates from NSSM MB22 and chemical composition from NSSM AAG21 (the model input corrected during the MCMC procedure). These models are listed in Table~\ref{tab:MCMC_results}, under the acronym MB22. The temperature profile is still determined by solving the equation of state, Eq.~\ref{eq:EOS}. Specifically, we examine how the thermodynamic variables influence the inferred composition of the solar core.

From the Table~\ref{tab:MCMC_results}, we observe that using MB22 thermodynamic coordinates yields lower median values for both the $X_{\rm{C}}$ and $Z_{\rm{C}}$ parameters compared to the helioseismic-based MCMC core model, with differences of a few percent. Regarding the model-predicted neutrino fluxes shown in Fig.~\ref{fig:MCMC_MB22_neutrinos}, switching thermodynamic coordinates doesn't significantly impact $\phi(\text{pp})$, $\phi(^7\text{Be})$ and $\phi(^8\text{B})$. Nevertheless, the calculated $\phi(\text{CNO})$ tends to be lower when using MB22 coordinates versus helioseismic coordinates. Overall the results are not dramatically impacted by the thermodynamic coordinates. This conclusion applies specifically to version EOS1 of FreeEOS. A future study could use a different equation of state or compare different versions of FreeEOS to assess errors arising from the equation of state.

\section{Discussion}\label{sec:Disc}
As illustrated in the previous sections, we showed that the solar neutrino fluxes and the solar luminosity, can be reproduced by treating the $X$ and $Z$ profiles with free parameters, using helioseismic coordinates, along with the temperature profile obtained by solving the equation of state. This typically requires an increase in the core metallicity and a decrease in the central hydrogen abundance. The inferred composition profiles are highly dependent on the nuclear reaction rate compilations used. In Sect.~\ref{sec:origin_compo}, we
first examine how the neutrino flux constraints drive the inferred
composition. In Sect.~\ref{sec:Z_center}, we then discuss the implications
for the central metallicity of the Sun and a possible evolutionary scenario to explain it.

\subsection{Origin of the inferred composition}
\label{sec:origin_compo}

The results of the toy model, i.e., the inferred core composition profiles, can be understood by examining the arguments of the integrals of the various neutrino fluxes, which are directly proportional to the nuclear reaction rates:
\begin{align}
\varphi_{\rm{pp}}(r) &= 4\pi r^2 \frac{1}{2}\rho^2 \mathcal{N}_1^2 N_A^2 \langle\,\sigma v\rangle_{11} \label{eq:phipp}\, \\
\varphi_{^{7}\rm{Be}}(r) &= 4\pi r^2\rho^2\mathcal{N}_4\mathcal{N}_1 N_A^2\sqrt{\frac{\langle\,\sigma v\rangle_{11}}{2\langle\,\sigma v\rangle_{33}}}\langle\,\sigma v\rangle_{34},\label{eq:phiBe}\\
\varphi_{^8\rm{B}}(r) &= 4\pi r^2\rho^2 \mathcal{N}_7 \mathcal{N}_1 N_A^2 \langle\,\sigma v\rangle_{17},\label{eq:phiB}\\
\varphi_{\rm{CNO}} (r) &= 4\pi r^2 \rho^2 \mathcal{N}_1 N_A^2(\mathcal{N}_{12} \langle\,\sigma v\rangle_{112} +  \mathcal{N}_{14} \langle\,\sigma v\rangle_{114} \nonumber \\ &+ \mathcal{N}_{16} \langle\,\sigma v\rangle_{116})\,,\label{eq:phiCNO}
\end{align}
The subscripts on $\mathcal{N}$ correspond to the following elements: $1$ indicates $^{1}$H, $4$ is $^{4}$He, $7$ is $^{7}$Be, $14$ is $^{14}$N, $12$ is $^{12}$C and $16$ is $^{16}$O. 

\begin{figure*}[tbp]
    \centering
    \includegraphics[width=1\linewidth]{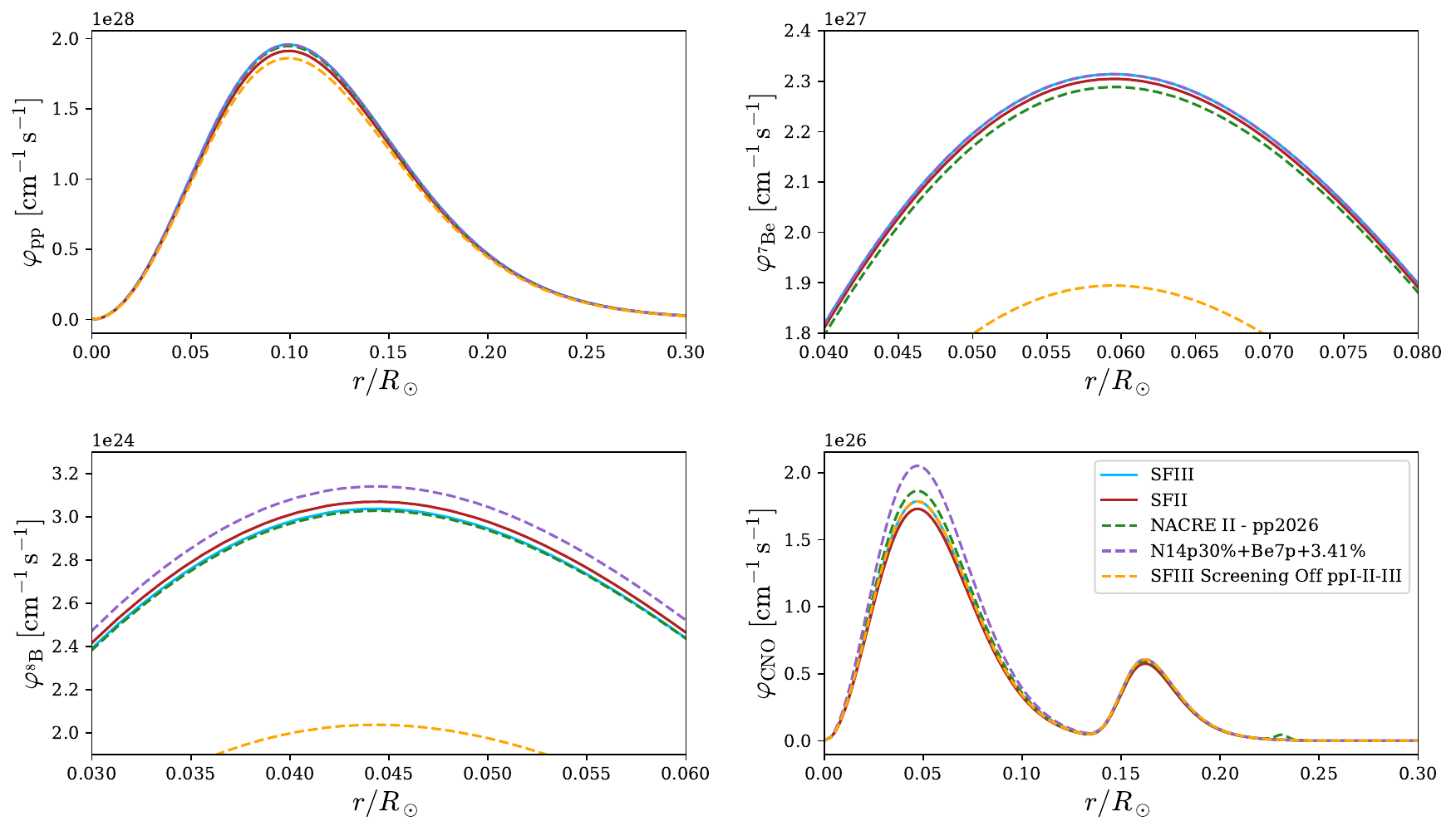}
    \caption{Arguments of the integrals described in Eqs. \ref{eq:phipp},\ref{eq:phiBe},\ref{eq:phiB}, and \ref{eq:phiCNO} for the NSSM model using the AAG21 abundances along with either SFIII, NACRE II, SFII reaction rates, or modified reaction rates. Upper left panel: Argument for the pp neutrinos. Upper right panel: Argument for the $^{7}$Be neutrinos. Lower left panel: Argument for the $^{8}$B neutrinos. Lower right panel: Argument for the CNO neutrinos.}
    \label{fig:ineut}
\end{figure*}

We plot these arguments of the integrals for $\phi_{\rm{pp}}$, $\phi_{\rm{Be}}$, $\phi_{\rm{B}}$ and $\phi_{\rm{CNO}}$ in Fig.~\ref{fig:ineut}, at fixed temperature and chemical composition. In other words, we computed these quantities using the NSSM AAG21 solar evolutionary model, varying the microphysical ingredients described in this study without recalibrating between changes, as doing so could introduce compensation effects (cf. \citet{Sandron2026}). We do not provide arguments for the solar core models listed in Table~\ref{tab:MCMC_results} because bias may arise from differences in temperature and composition. We note that, for fixed thermodynamic quantities, the arguments of $\phi(\text{pp})$ and $\phi(^8\text{B})$ are similar between SFIII and NACRE II-pp2026. However, for SFII, these arguments are lower in one case and higher in the other. The argument of $\phi(^7\text{Be})$ remains essentially consistent across the three compilations examined in this study. Regarding the argument of $\phi(\text{CNO})$, NACRE II-pp2026 exhibits a higher value, while SFII shows a lower one. Additionally, it is clear that adjusting the reaction rates of $^7\text{Be}(\text{p},\gamma){^8\text{B}}$ and $^{14}\text{N}(\text{p},\gamma){^{15}\text{O}}$ increases their respective arguments. Conversely, removing electronic screening, which decreases the reaction rates, results in lower arguments.

To fully grasp the reasoning, we can first notice that the $X$ profile is adjusted during the MCMC iterations to match the $\phi(\text{pp})$, while remaining within the uncertainties of $L_\odot$, thus being ``locked'' by these two constraints. As the $\phi(^7\text{Be})$ and $\phi(^8\text{B})$ are more constrained than the $\phi(\text{CNO})$, the MCMC is mainly driven by these fluxes. Due to their high temperature sensitivity, matching these flux constraints, requires an increase in the temperature within their production region to better match the model fluxes with observed values, which is achieved as shown in Fig.~\ref{fig:twinplot_temp_kappa}. This change is achieved by increasing the metals abundance in the solar core. This can also be understood by noting that raising the mean molecular weight, which increases temperature via the ideal gas relation ($T\propto\mu P/\rho$), can be done by increasing the central metallicity and decreasing hydrogen abundance. Both effects, the higher temperature and increased metals, benefit the model by improving the predicted CNO flux. The key point is that as the model's predicted CNO flux improves due to the adjustments driven by the  $^7\text{Be}$ and $^8\text{B}$ flux constraints, the CNO constraint starts being taken into account. Consequently, the differences in the $\varphi_\text{CNO}$ become important. In summary, the CNO constraint plays a key role mainly because it nearly aligns with the adjustments driven by the $^7\text{Be}$ and $^8\text{B}$ constraints. Otherwise, this CNO constraint would have been less important in the analysis. 

Ultimately, the different inferred central metallicities arise from a combination of changes initially driven by the $\phi(^7\text{Be})$ and $\phi(^8\text{B})$, and, if significant enough, by the $\phi(\text{CNO})$ constraint. Typically, the lower $^{14}\text{N}(\text{p},\gamma)^{15}\text{O}$ reaction rate in the SFII compilation, as shown in Fig.~\ref{fig:ineut}, leads to higher $\rm{Z}_C$ median values, while the higher reaction rate, Fig.~\ref{fig:ineut}, in the NACRE II-pp2026 compilation results in lower central metallicity. The inferred central metallicity in the screening cases appears counterintuitive at first glance. Indeed, one would expect higher values in the ppI-ppII and ppIII unscreened core models, but this is not what the results show. In both scenarios, raising the temperature is essential to satisfy the $\phi(^7\text{Be})$ and $\phi(^8\text{B})$ constraints, likely more so when ppI-II-III are unscreened, since the arguments are lower, as shown in Fig.~\ref{fig:ineut}. This can be achieved by increasing $Z_C$ and decreasing $X_C$, both of which raise $\mu$ and, in turn, $T_C$. Reaching the higher $T_C$ required by the reduced argument demands an even more substantial decrease in $X_C$ and an increase in $Z_C$ (compared to the SFIII screened model), as illustrated in Fig.~\ref{fig:Composition_profiles_compi+screening}. However, these changes tend to push the model’s $\phi(\text{CNO})$ outside the observational uncertainties, as shown in Fig.~\ref{Fig:neutrinoflux_ZMCMC}. Conversely, the adjustment in the unscreened ppI case allows the model to improve its agreement with the $\phi(\text{CNO})$ constraint, coupled with a further increase of $Z_C$. Consequently, in the first case, the impact of the CNO constraint is much less significant, while in the second case, its impact actively influences the outcome, which may explain the resulting $Z_{\rm{C}}$ values.

As highlighted in Section~\ref{sec:ChemicalComposition}, some seismic solar core models fail to satisfy some neutrino flux constraints. These inconsistencies may imply several possibilities. First, the difficulty in matching the pp flux probably results from a combination of a decreased reaction rate, which produces fewer pp neutrinos, and a reduced central hydrogen abundance. The reaction rate is intrinsically lower in some cases, as in SFII and the screening cases (see Fig.~\ref{fig:ineut}), and is further reduced by the lower $X_C$, since the pp reaction rate is $\propto X_C^2$. Second, this problem is also related to the disagreement with regard to $\phi(^7\text{Be})$, indicating that our current nuclear reaction rate configuration might not have a single solution or that we are missing some degrees of freedom to satisfy all these constraints. 

\subsection{Discussion on $Z_{\text{center}}$}
\label{sec:Z_center}

As presented in section~\ref{sec:ChemicalComposition}, our results suggest that current uncertainties in the 
$^{14}\text{N}(\text{p},\gamma)^{15}\text{O}$ reaction rate, combined with inherent differences among nuclear reaction rate compilations and the uncertainty on the measured CNO flux, limit our ability to confidently determine the solar core's metallicity. Adjusting these parameters leads to significant variations in the median $Z_{\rm{C}}$ value. Nonetheless, when derived from different reaction rate compilations (excluding SFII) or their associated uncertainties, the inferred metallicities all fall within each other's $1\,\sigma$ ranges. Additionally, the \citet{Kunitomo2025} result ($Z_{\rm{C}}\approx0.01618$) lies within the overall $1\,\sigma$ range of all solar core models 
based on these reaction rate uncertainties and is only 
$\sim0.4\,\sigma$ away from being fully consistent with the SFIII-inferred metallicity, implying that no decisive conclusion can be reached regarding the controversy on solar abundances. This also indicates that neutrino flux analysis alone is not a sufficiently strong criterion to favor a particular abundance mixture, underscoring that the solar modeling problem extends beyond abundance issues alone. Moreover, an independent determination of the CNO flux, potentially with different systematics than \citet{Borexino2020}, 
would help strengthen confidence in this value and better constrain the central metallicity.

Although being a static analysis, the high central metallicity found in this study can still be explained by an evolutionary scenario related to the Sun's formation. We propose the following mechanism to account for central metallicities similar to our results at the Sun’s age:
\begin{enumerate}[i]
    \item In the protosolar phase, accretion history determines $Z_{\text{C}}$. The composition of accreted gas from the protosolar disk is expected to be metal-rich due to pebble drift in the early phase (<~2 Myr) and metal-poor in the late phase due to dust depletion of protoplanet formation. Such variable composition of accretion creates a metal-rich solar core at ZAMS (Zero Age Main Sequence). We note that the accretion effect is limited by the observational constraints on the accretion rates of protoplanetary disks and the surface metallicity of the present-day Sun (see Fig.~A4 of \citet[][]{Kunitomo2022}).
    \item In the early MS (Main Sequence) (30–100 Myr), an incomplete CNO cycle and out-of-equilibrium $^3\rm{He}$ burning increase $Z_{\text{C}}$.
    \item In the MS, gravitational settling increases $Z_{\text{C}}$, while it decreases the surface metallicity that should meet the observational constraint at the present day.
    \item Also, in the MS, the solar wind/mass-loss effects may selectively remove metals from the solar surface \citep[][]{Zhang2019,2025Buldgen}, which allows for a higher bulk solar metallicity at ZAMS and, in turn, a higher $Z_{\text{C}}$ at the present day.
\end{enumerate}

To achieve central metallicities comparable to our findings, solar evolutionary models require further investigation into solar-wind modeling, the accretion phase has already been well studied in \citet[][]{Kunitomo2021,Kunitomo2022,Kunitomo2025}. Although the effects of solar winds have been investigated in \citet[][]{Zhang2019}, the composition of these winds (helium-poor) warrants further scrutiny.

\section{Conclusion}\label{Sec:Conc}
This study presented a new inference framework using parametric profiles of the solar core composition combined with helioseismic profiles, and coupled with an MCMC algorithm, to reproduce the solar neutrino fluxes and solar luminosity. We started in Sect.~\ref{sec:ToyModel} by presenting the parametric composition profiles and the development of this toy model, before describing the general computational scheme in Sect.~\ref{sec:CoreModelscomputation}. In Sect.~\ref{sec:CoreModels}, we presented the 
full set of solar core models computed in this study, before discussing, in 
Sect.~\ref{sec:ChemicalComposition}, the effects of nuclear reaction rate compilations and electronic screening on the inferred chemical composition, and, in Sect.~\ref{sec:ThermodynamicCoordinates}, the impact of the adopted thermodynamic coordinates.

We find that satisfying the solar neutrino fluxes and the solar luminosity constraints requires a rise in the central metallicity and a decrease in the central hydrogen abundance, whatever the physical ingredients tested, as presented in Sect.~\ref{sec:ChemicalComposition}. The solution, i.e., the inferred metallicities, is strongly dependent on the nuclear reaction rates used, reflecting intrinsic differences among the rates that impact the production of $\nu_{^7\text{Be}}$, $\nu_{^8\text{B}}$, and $\nu_{\text{CNO}}$, especially when the adjustments driven by $\phi(^7\text{Be})$ and $\phi(^8\text{B})$ also help to satisfy the CNO constraint. For the SFII compilation, the $\rm{Z}_C$ value should be increased up to $Z_{\rm{C}} =0.02142^{+0.003098}_{-0.002380}$, whereas with NACRE II - pp2026, $Z_{\rm{C}}=0.01908^{+0.002433}_{-0.002124}$. Accounting for uncertainties in two key nuclear reaction rates and for different electronic screening prescriptions further shifts the inferred median central metallicity considerably, motivating further theoretical investigation of both effects to reach robust conclusions on the properties of the solar core. By contrast, we showed in Sect.~\ref{sec:ThermodynamicCoordinates} that the choice of thermodynamic coordinates has only a minor effect on the results (when using FreeEOS).

In conclusion, our inference tool suggests that a rise in central metallicity is required to reproduce the solar neutrino fluxes and luminosity, combined with helioseismic profiles, in a model that matches Asplund's photospheric abundances and includes macroscopic mixing at the base of the convective envelope to account for lithium and beryllium depletion. This result aligns with \citet{Kunitomo2025} and further 
supports incorporating the Sun's formation history, along with mass-loss effects, into evolutionary solar models. However, current uncertainties in reaction rates, along with intrinsic differences among nuclear reaction rate compilations and CNO flux’s measurement uncertainties, hinder our ability to confidently determine the solar core’s metallicity.

\begin{acknowledgements}
We thank the referee for their careful reading of the
manuscript. GB acknowledges support as a Research Associate of the Fonds National de la Recherche Scientifique (FNRS). MK was supported by JSPS KAKENHI Grant Nos. JP24K07099 and JP24K00654.

\end{acknowledgements}

\bibliography{biblioarticleMCMC}

\clearpage
\begin{appendix}

\section{Additional figures}
\label{app:AddFig}

\begin{figure}[htbp]
    \centering
    \includegraphics[width=1\linewidth]{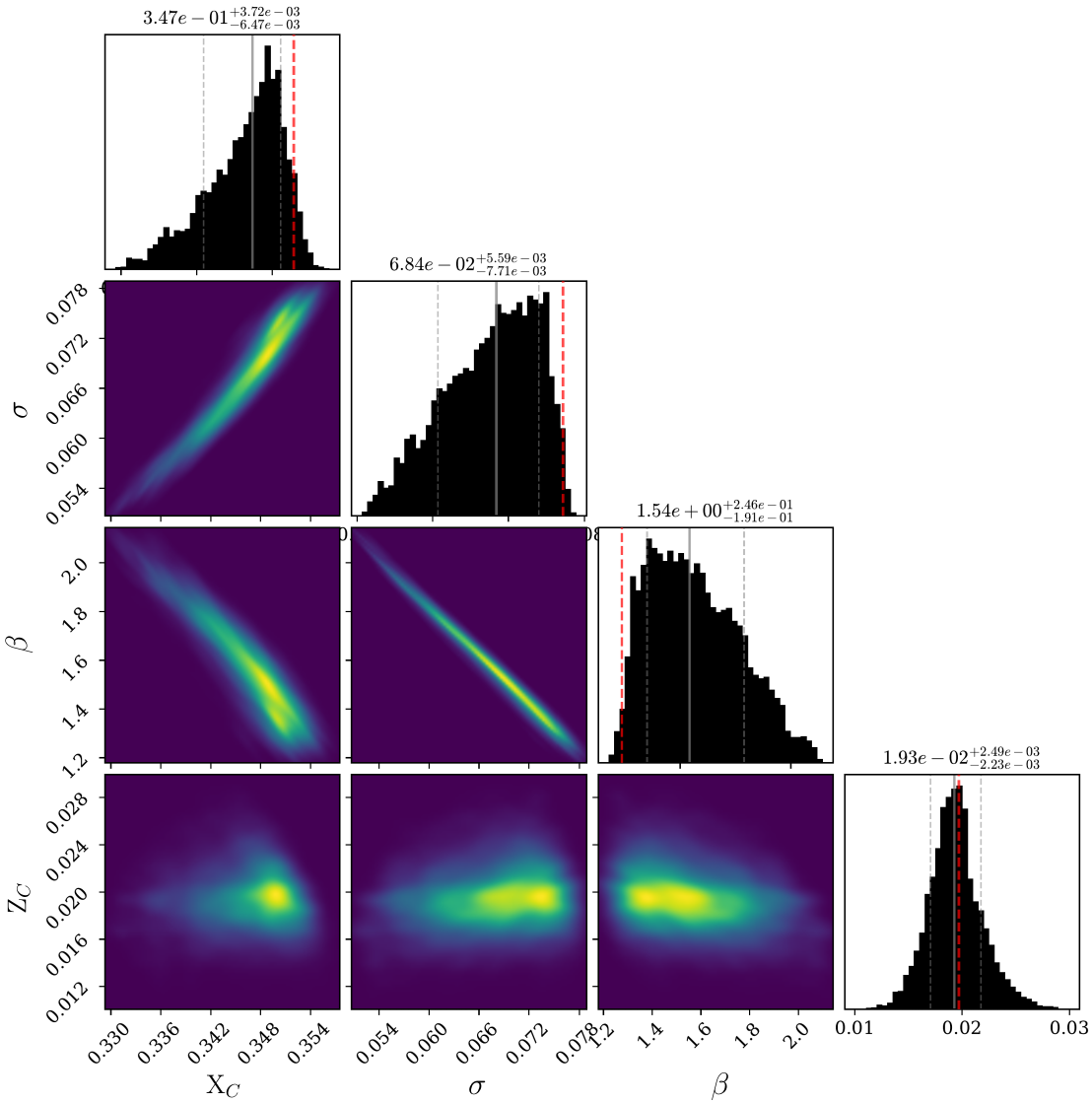}
    \caption{Corner plot of the MCMC analysis using the solar core composition parametric profile with the observational constraints presented in Table \ref{table:Observational_constraints} and using SFIII reaction rates. The red dotted line represents the maximum of the likelihood solution. The solid gray line indicates the median, and the gray dotted lines show the $1\,\sigma$ uncertainty, assuming a Gaussian distribution. The other panels illustrate the covariance between the free parameters.
}
    \label{app:corner_MCMC_SFIII}
\end{figure}

\begin{figure}[htbp]
    \centering
    \includegraphics[width=1\linewidth]{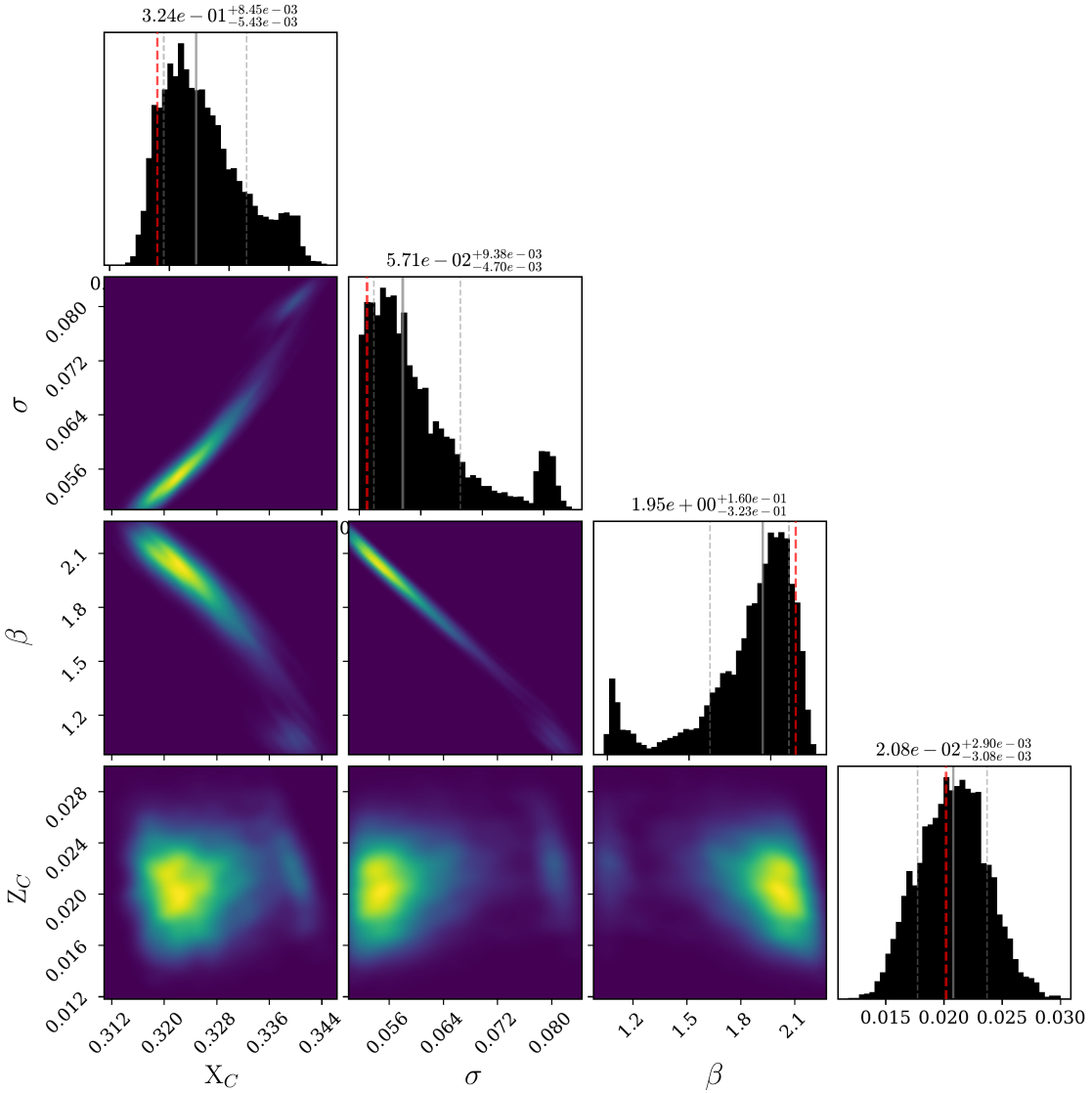}
    \caption{Corner plot of the MCMC analysis using the solar core composition parametric profile with the observational constraints presented in Table \ref{table:Observational_constraints} and using SFIII reaction rates with electronic screening deactivated for the ppI, ppII, and ppIII chains. The red dotted line represents the maximum of the likelihood solution. The solid gray line indicates the median, and the gray dotted lines show the $1\,\sigma$ uncertainty, assuming a Gaussian distribution. The other panels illustrate the covariance between the free parameters.
}
    \label{app:corner_MCMC_Screening}
\end{figure}

\begin{figure}[htbp]
    \centering
    \includegraphics[width=1\linewidth]{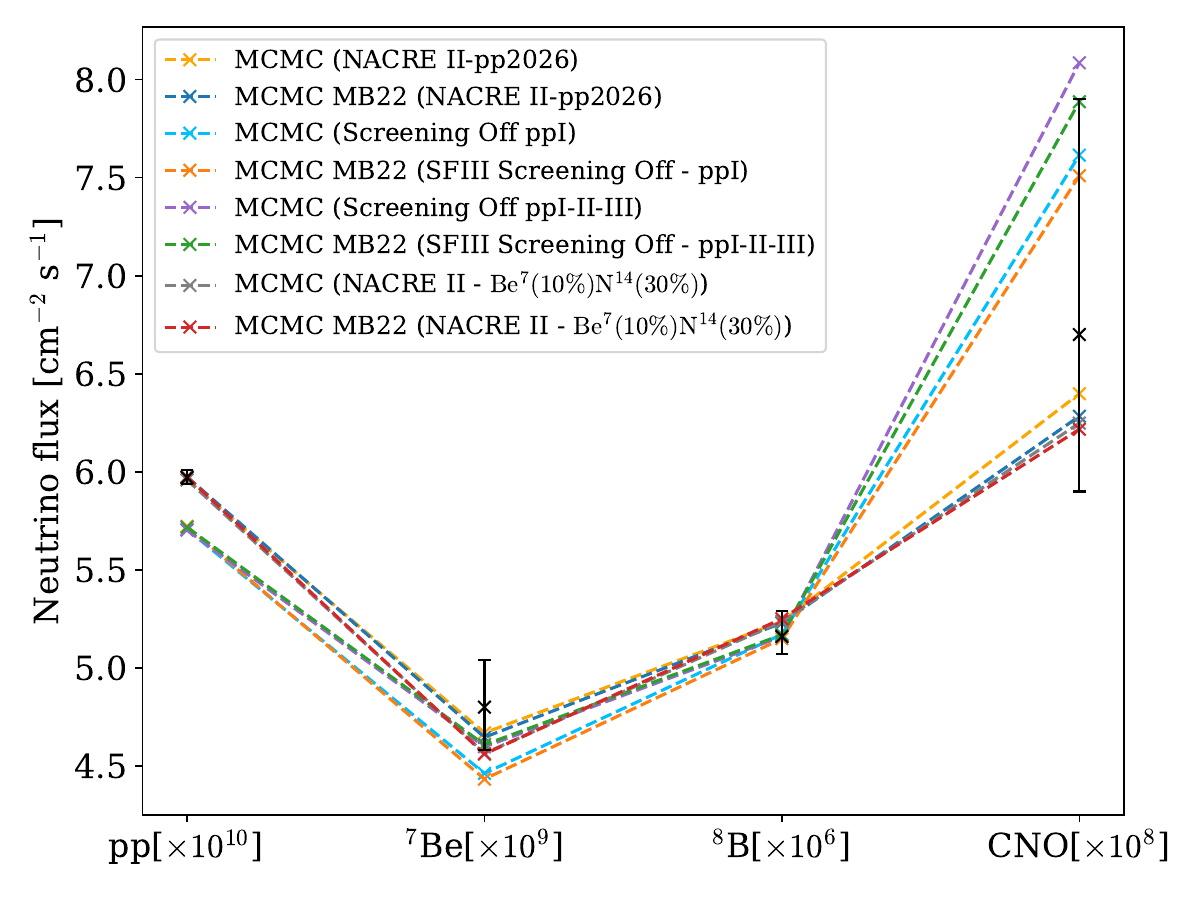}
    \caption{Predicted solar neutrino fluxes ($\text{pp},{^7}\text{Be},{^8}\text{B}$ and $\text{CNO}$) for different solutions of the MCMC core model are shown using the median values of the final parameters distributions. These models use different reaction rates configurations and either use the seismic thermodynamic coordinates or the MB22 ones.
}
    \label{fig:MCMC_MB22_neutrinos}
\end{figure}
\end{appendix}

\end{document}